\documentclass[aps,prx,onecolumn,superscriptaddress]{revtex4-2}  
\usepackage{amsmath,amssymb,bm,bbm} 
\usepackage{graphicx}  
\usepackage{booktabs,makecell,tabularx}
\usepackage{color} 
\usepackage{tikz}
\usepackage[dvipsnames]{xcolor}
\usepackage[papersize={8.5in,11in}, portrait,
            top=2.5cm, left=2cm, right=2cm, bottom=2.5cm]{geometry}
\usepackage[pdftex]{pdfpages}
\makeatletter
\AtBeginDocument{\let\LS@rot\@undefined}
\makeatother
\usepackage[colorlinks=true]{hyperref}  
\usepackage[mathscr]{euscript}
\usepackage[section]{placeins}
\DeclareMathAlphabet{\mathpzc}{OT1}{pzc}{m}{it}
\hypersetup{
    bookmarks=true,         
    unicode=false,          
    pdftoolbar=true,        
    pdfmenubar=true,        
    pdffitwindow=false,     
    pdfstartview={FitH},    
    pdfsubject={},   
    pdfcreator={},   
    pdfproducer={}, 
    pdfkeywords={} {} {}, 
    pdfnewwindow=true,      
    colorlinks=true,       
    linkcolor=magenta, 
    citecolor=blue,        
    filecolor=magenta,      
    urlcolor=blue           
}

\usepackage{amsfonts}
\usepackage{upgreek}
\usepackage{slashed}
\usepackage{latexsym}

\newcommand{\beq}{\begin{equation}}
\newcommand{\eeq}{\end{equation}}
\def\bea{\begin{eqnarray}}
\def\eea{\end{eqnarray}}

\renewcommand{\approx}{\simeq}

\definecolor{wrongultramarine}{rgb}{1,0.5,0}

\begin{document}


\title{Thermal quantum criticality of the Ising model in two spatial dimensions}

\author{Julia Wei}
\affiliation{Department of Physics, Harvard University, Cambridge MA 02138, USA}

\author{Anders W. Sandvik}
\affiliation{Department of Physics, Boston University, 590 Commonwealth Avenue, Boston, Massachusetts 02215, USA}

\author{Norman Y. Yao}
\affiliation{Department of Physics, Harvard University, Cambridge MA 02138, USA}

\author{Subir Sachdev}
\affiliation{Department of Physics and Leinweber Institute for Theoretical Physics, Harvard University, Cambridge MA 02138, USA}

\date{\today
\\
\vspace{0.4in}}

\begin{abstract}
The quantum-critical state of the transverse-field Ising model in two spatial dimensions is the simplest many-body state without quasiparticle excitations, yet few accurate results are available for its universal properties at low nonzero temperature ($T$). Using imaginary-time Monte Carlo simulations, we compute the universal constants characterizing the correlation length and non-Gaussianity of order-parameter correlations. We also compute the corresponding quantities for classical $\Phi^4$ field theory in two spatial dimensions, which has been proposed as an effective description of the quantum-critical Ising model at $T>0$. To test this description, we compare the fluctuation-dissipation relations of the two models and find a difference of only $6\%$. 
We propose a quantitative matching procedure between the models based on their correlation lengths and non-Gaussianities, and determine the Ginzburg number $\mathcal{G}_\ast$ of the $\Phi^4$ theory corresponding to the quantum-critical Ising model. The extension to dynamical properties will be addressed in a subsequent paper.
\end{abstract}

\maketitle

\section{Introduction}
\label{sec:intro}

The critical point of the classical Ising model is among the most extensively studied strongly interacting conformal field theories in three spatial dimensions, and many critical exponents and ratios are very precisely known \cite{Vicari02,YinChen23,Simmons25,Zhou26}. The same universal quantities also apply  to the quantum Ising model in a transverse field in two spatial dimensions at zero temperature ($T$), because its temporal direction maps onto the third spatial direction of the classical Ising model. This quantum model is of great interest because it is the simplest many-body quantum system without any quasiparticle excitations. 
The quantum Ising model in one dimension is a strongly interacting model of spins, but it does have fermion quasiparticles which are non-local in terms of the spin operators. 
Moreover, strongly interacting states in two dimensions, like the fractional quantum Hall states, can have exotic quasiparticle excitations which carry fractional charge and statistics. 
But, as far we know, there are no non-local quasiparticles of any type for the two-dimensional quantum-critical Ising model. 
Its $T>0$ dynamics is expected to be chaotic \cite{SS97,SS99}, analogous to that of the Sachdev-Ye-Kitaev model \cite{SY92,MSS16,kitaev2018} and black hole quasi-normal modes \cite{Son02,Dodelson26}.

Unlike the classical Ising model in $3+0$ spacetime dimensions, there are relatively few studies of the universal properties of the $2+1$-dimensional quantum-critical Ising model at $T>0$. The familiar $\epsilon$ expansion of the classical Ising model fails \cite{SS97}, and only certain static and thermodynamic properties have been obtained by numerical studies 
\cite{Hasenbusch10a,Hasenbusch12,Hasenbusch15,Krempa15,Alessio25,Alessio26,Matos26}. The recent realization of the quantum-critical Ising model by Rydberg atoms trapped in optical tweezer arrays \cite{Ebadi21,Manovitz25,doi:10.1126/science.adq0278} makes it important to obtain further results at $T>0$. There are theoretical results for the quantum Ising model in one spatial dimension \cite{Young97,Steinberg18,Sandvik26}, and these compare well with experiments \cite{Imai14,Armitage22}, but the two-dimensional case has so far remained intractable. 

\begin{figure}
\centering
\includegraphics[width=5in]{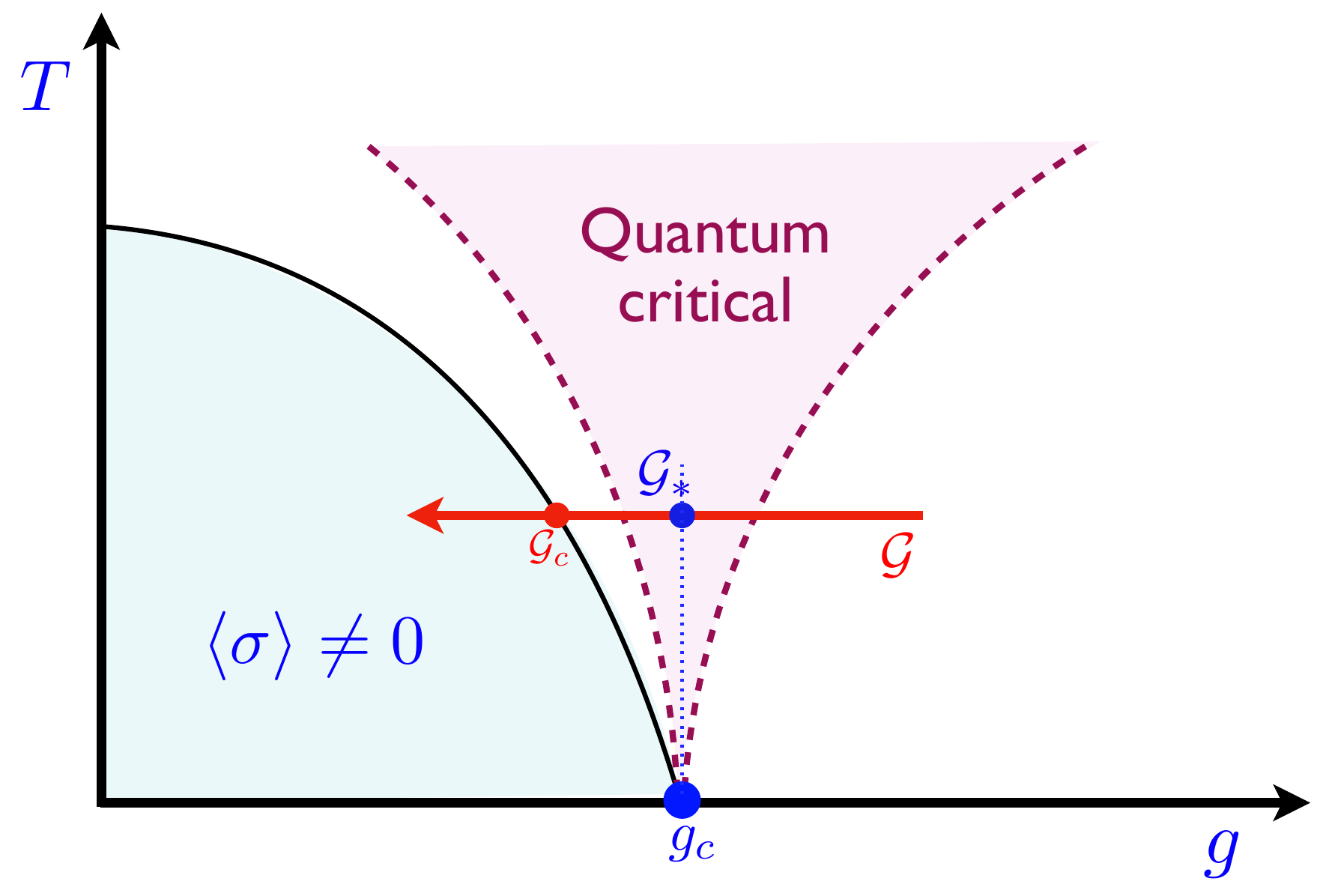}
\caption{Phase diagram of the quantum Ising model in $2+1$ dimensions as a function of the tuning parameter $g$ and temperature $T$. The $2+1$-dimensional quantum critical point is at $g = g_c$ and $T = 0$. At $T > 0$, the phase transition involving onset of a non-zero value of $\langle \sigma \rangle$ is in the Onsager free-fermion two-dimensional universality class. 
We map the quantum model to a classical $\Phi^4$ field theory in two spatial dimensions described in Section~\ref{sec:I}, and the latter is characterized by a dimensionless Ginzburg number $\mathcal{G}$. Quantum critical scaling implies $\mathcal{G}$ is a function only of $(g-g_c)/T^{1/\nu}$, as in Eq.~(\ref{eq:43}). The value of $\mathcal{G}_c$ is in Eq.~(\ref{eq:Gc}) \cite{Loinaz:1997az}, and we determine the value $\mathcal{G}_\ast$ in Section~\ref{sec:III}.
}
\label{fig1}
\end{figure}

As a specific microscopic model, we may consider the Ising model in a transverse field on the square lattice \cite{Blote02,Huang20,Zurek22,Sandvik25} with Hamiltonian 
\begin{align}
    H = - J \sum_{\langle i j \rangle} \hat{\sigma}^z_i \hat{\sigma}^z_j - \Gamma \sum_i \hat{\sigma}^x_i \,, \label{Hsquare}
\end{align}
where $\hat{\sigma}^{x,y,z}$ are Pauli matrices acting on qubits on each site $i$.
This has a quantum critical point at $\Gamma/J \approx  3.04438(2)$~\cite{Blote02}.
Let $g = \Gamma/J$ be the tuning parameter across the $T=0$ quantum critical point at $g=g_{c}$, with the Ising order present for $g<g_{c}$ at $T=0$. Then for $T>0$ and $g$ close to $g_c$, we can sketch the phase diagram in Fig.~\ref{fig1}.
For low $T$ and $g$ close to $g_c$, the 
Ising order parameter susceptibility obeys the scaling form 

\begin{equation}
\begin{aligned}
\chi_{\mathrm{q}}\left(k, i \omega_{n}\right) & =\int d^{2} x \int_{0}^{1 / T} d \tau e^{-i k x+i \omega_{n} \tau}\langle\sigma(x, \tau) \sigma(0,0)\rangle \\
& =\frac{A}{T^{2-\eta}} \mathcal{F}_{\chi \mathrm{q}}\left(\frac{c k}{T}, \frac{i \omega_{n}}{T}, \frac{g-g_{c}}{T^{1 / \nu}}\right),
\end{aligned} \label{e1}
\end{equation}
where $\sigma \sim \hat{\sigma}^z$ is the continuum Ising order parameter, $\tau$ is imaginary time, $\omega_{n} = 2n\pi T$ is a Matsubara frequency, $c$ is the velocity of `light', $\nu$ is a critical exponent of the three-dimensional classical Ising model, $A$ is a cut-off dependent pre-factor we shall not be interested in, and $\mathcal{F}_{\chi \mathrm{q}}$ is a universal scaling function (apart from the overall amplitude associated with $A$); we set $\hbar=k_B =1$. The real-frequency dynamic susceptibility $\chi_{\mathrm{q}}(k, \omega)$ is obtained by analytic continuation, which is not easily done from the imaginary time data. The purpose of this paper is to obtain new information on the static and dynamic properties encoded in $\mathcal{F}_{\chi \mathrm{q}}$ at $g=g_c$.

We begin in Section~\ref{sec:II} by presenting numerical results on universal static properties at $g=g_c$ at $T>0$. These can be obtained from a simulation of the classical $3+0$-dimensional Ising model in a slab geometry, where the length of the imaginary-time direction is $1/T$. We compute the spatial correlation length from the second moment of the two-point correlator of $\sigma$.
We also define and compute a 4-point correlator of $\sigma$ which provides a valuable measure of the non-Gaussianity of the $\sigma$ fluctuations.

Section~\ref{sec:I} presents numerical simulation results on the classical $\Phi^4$ field theory in two dimensions. Formally, this section is independent of the quantum Ising model, and can be read on its own.
We compute the correlation length and the non-Gaussianity of $\Phi$ fluctuations as functions of a dimensionless Ginzburg number, $\mathcal{G}$, characterizing the coupling constants of the $\Phi^4$ field theory.

Section~\ref{sec:III} builds on the connection between the $2+1$-dimensional quantum Ising model at $T>0$ and the 2-dimensional classical $\Phi^4$ field theory proposed in Refs.~\cite{SS97,SS99}. Here we make the connection quantitatively accurate by matching the numerical results on the correlation length and non-Gaussianity obtained by 
Sections~\ref{sec:II} and \ref{sec:I}. This connection enables computation of the Ginzburg number $\mathcal{G} = \mathcal{G}_\ast$ of the classical $\Phi^4$ field theory at the coupling $g=g_c$ of the quantum Ising model, noted in Fig.~\ref{fig1}.

Section~\ref{sec:III} also examines the value of the following `fluctuation-dissipation' ratio at the $g=g_c$ quantum critical point of the Ising model
\begin{equation}
\mathcal{C} = \frac{\int (d \omega/(2 \pi))\, S_{\mathrm{q}} (k=0,\omega)}{T \chi_{\mathrm{q}} (k=0, \omega = 0)} = \frac{\displaystyle \int d^{2} x \int_{0}^{1/ T} d \tau\langle\sigma(x, \tau) \sigma(0, \tau)\rangle}{\displaystyle \int d^{2} x \int_{0}^{1 / T} d \tau\langle\sigma(x, \tau) \sigma(0,0)\rangle},
\label{e32}
\end{equation}
where $\tau$ is imaginary time, and $S_{\mathrm{q}} (k, \omega)$ is the dynamic structure factor of the quantum Ising model. 
Using the quantum fluctuation-dissipation theorem in the classical limit, where the spectral density is significant only for $\hbar \omega \ll k_B T$, we obtain $\mathcal{C} =1$ for any classical theory (see Eq.~(\ref{STchi})), including the classical $\Phi^4$ field theory \cite{RMPHH}. So one way to measure the accuracy of the mapping of the quantum-critical Ising model to the classical $\Phi^4$ field theory is by the deviation of the value of $\mathcal{C}$ from unity. Our numerical simulation of the quantum-critical Ising model finds $\mathcal{C} =  1.060(3)$ in Fig.~\ref{fig4}, indicating a 6\% accuracy of the mapping to the classical $\Phi^4$ field theory by this method.

The dynamic properties in the quantum-critical region of Fig.~\ref{fig1} will be described in a subsequent publication. This will also explore other methods of determining the accuracy 
of mapping the $\Phi^4$ theory to the Ising model.

\section{Universal static properties of the quantum Ising model}
\label{sec:II}

This section studies the quantum critical point of the two-dimensional transverse-field Ising model in Eq.~(\ref{Hsquare}). This can be studied numerically directly, as in Refs.~\cite{Blote02,Huang20,Zurek22,Sandvik25}. However, here we employ the mapping to the critical point of the classical three-dimensional (3D) Ising model as in Refs.~\cite{Hasenbusch10,Ferrenberg18,Hasenbusch21,Bonanno22}, which has the same universal properties. We simulate the standard partition function,
\begin{align}
    \mathcal{Z} = \sum_{\sigma_i = \pm 1} \exp \left( - J \sum_{\langle i j \rangle}
    \sigma_i \sigma_j \right),
\end{align}
on a cubic lattice of size $L \times L \times L_z$ with periodic boundary conditions in all three directions. We study correlators of the Ising order parameter, $\sigma \sim \sigma_i$, at the critical coupling $J \approx 0.221 654 626(5)$~\cite{Ferrenberg18}.
The inverse temperature $1/T$ of the quantum model maps to the circumference $L_z$ along the imaginary-time direction, $c/T = L_z$. An advantage of this classical representation is that the isotropic couplings yield velocity $c=1$. 

We first compute the spatial correlation length. A related correlation time has been computed \cite{Janke00,Whitsitt16} for the $\mathbb{T}^2 \times \mathbb{R}$ spacetime geometry, where space is a $L \times L$ torus and $T \rightarrow 0$ ($L_z \rightarrow \infty$, $L_z \gg L$). However, our interest here is in the $\mathbb{R}^2 \times S^1$ spacetime geometry, where $L \gg L_z$, and both lengths are much larger than the lattice spacing. In the latter case, the spatial correlation length is finite and is universally proportional to $L_z$. In the field theory parlance, this would be the inverse `thermal mass' of the quantum-critical Ising theory in $2+1$ dimensions.

For computational convenience, we compute the second-moment correlation length using the zero-frequency susceptibility,
\begin{equation}
\xi_{\mathrm{q}}^{2}=\left.\chi_{\mathrm{q}}(k, \omega=0) \frac{\partial\left[\chi_{\mathrm{q}}(k, \omega=0)\right]^{-1}}{\partial k^{2}}\right|_{k^{2}=0}\,.
\label{defqxi}
\end{equation}
This differs from the inverse thermal mass, which is defined in terms of a pole of the susceptibility at imaginary momenta.
The form (\ref{e1}) implies the scaling form:
\begin{equation}
\xi_{\mathrm{q}}^{2}=\frac{c^{2}}{T^{2}} \mathcal{F}_{\xi \mathrm{q}} \left(\frac{g-g_{c}}{T^{1 / \nu}}\right) \label{eq:30}\,.
\end{equation}
For $d$ spatial dimensions, this scaling function was computed to leading order in $\epsilon=3-d$ at $g=g_{c}$ in Ref.~\cite{SS97},
\begin{equation}
\frac{1}{\mathcal{F}_{\xi \mathrm{q}}(0)}=\frac{2 \pi^{2}}{9} \epsilon+\ldots, \label{e12}
\end{equation}
but there is no systematic method to estimate higher-order corrections. 

With the aim of ultimately relating to the quartic coupling in the effective $\Phi^4$ theory, we define a measure of the non-Gaussianity of the critical thermal fluctuations 
of the quantum Ising model by computing the following connected 4-point correlator
\begin{equation}
\begin{aligned}
\chi_{4 \mathrm{q}}\left(z_{1}, z_{2}, z_{3}, z_{4}\right)= & \left\langle\sigma\left(z_{1}\right) \sigma\left(z_{2}\right) \sigma\left(z_{3}\right) \sigma\left(z_{4}\right)\right\rangle-\left\langle\sigma\left(z_{1}\right) \sigma\left(z_{2}\right)\right\rangle\left\langle\sigma\left(z_{3}\right) \sigma\left(z_{4}\right)\right\rangle \\
& -\left\langle\sigma\left(z_{1}\right) \sigma\left(z_{3}\right)\right\rangle\left\langle\sigma\left(z_{2}\right) \sigma\left(z_{4}\right)\right\rangle-\left\langle\sigma\left(z_{1}\right) \sigma\left(z_{4}\right)\right\rangle\left\langle\sigma\left(z_{2}\right) \sigma\left(z_{3}\right)\right\rangle\,,
\end{aligned} \label{eq:4point}
\end{equation}
where
\begin{equation}
z_{i} \equiv\left(x_{i}, \tau_{i}\right)
\end{equation}
is a $2+1$-dimensional spacetime co-ordinate. From this correlator we define the non-Gaussianity ratio, $\mathcal{N}_{\mathrm{q}}$, which is independent of the field scale of $\sigma$:
\begin{equation}
\mathcal{N}_{\mathrm{q}}=\frac{1}{\left[\chi_{\mathrm{q}}(k=0, \omega=0)\right]^{2}} \int_{0}^{1 / T} d \tau_{1} d \tau_{2} d \tau_{3} \int d^{d} x_{1} d^{d} x_{2} d^{d} x_{3} \chi_{4 \mathrm{q}}\left(0, z_{1}, z_{2}, z_{3}\right)\,, \label{eq:defN}
\end{equation}
where we have given the form in general spatial dimension $d$.
We can deduce from (\ref{e1}) that $\mathcal{N}_{\mathrm{q}}$ obeys the scaling form:
\begin{equation}
\mathcal{N}_{\mathrm{q}}=\frac{c^{d}}{T^{d+1}} \mathcal{F}_{\mathcal{N} \mathrm{q}}\left(\frac{g-g_{c}}{T^{1 / \nu}}\right)\,. \label{e10}
\end{equation}
To leading order in $\epsilon = 3-d$, in the notation of Ref.~\cite{SS97}, at $g=g_c$ we obtain
\begin{align}
    \mathcal{N}_q = -\frac{g^\ast \xi_q^4}{cS_4}\,,
\end{align}
where $g^\ast$ is the Wilson-Fisher fixed point coupling, and $S_d = 2/(\Gamma (d/2)(4\pi)^{d/2})$.
Evaluating this to leading order in $\epsilon$,

\begin{equation}
\mathcal{F}_{\mathcal{N} \mathrm{q}}(0)=-\frac{108}{\pi^2 \epsilon} +\ldots,
\end{equation}
but there is again no systematic approach to higher-order corrections.

We can relate $\mathcal{N}_{\mathrm{q}}$ to the Binder ratio, $\mathcal{B}_{I3}$, using the total magnetization $M_{I3}$:
\begin{equation}
M_{I 3}=\int_{0}^{1 / T} d \tau \int_{0}^{L} d^{2} x \, \sigma(z) \,, \quad \mathcal{B}_{I3}=\frac{\left\langle M_{I 3}^{4}\right\rangle}{\left\langle M_{I 3}^{2}\right\rangle^{2}}\,. \label{eq:defBq}
\end{equation}
Then
\begin{equation}
\mathcal{N}_{\mathrm{q}}=\frac{L^{2}}{T}\left(\mathcal{B}_{I3}-3\right)\,.\label{e2}
\end{equation}
Note that the $L \rightarrow \infty$ limit of (\ref{e2}) is finite even at the $g=g_{c}$ critical point of the quantum Ising model. There is a divergence only 
for some $g<g_{c}$, where we hit the critical line of the thermal phase transition (see Fig.~\ref{fig1}). 

If the simulation is carried out for a classical 3D Ising model with $c=1$ and $L_{z}=1 / T$, then we can combine (\ref{e10}) and (\ref{e2}) to write 
\begin{equation}
\mathcal{F}_{\mathcal{N} \mathrm{q}}\left(\frac{g-g_{c}}{T^{1 / \nu}}\right)=\left(\frac{L}{L_{z}}\right)^{2}\left(\mathcal{B}_{I3}-3\right)\,.\label{e11}
\end{equation}
We have to take the limit $L \rightarrow \infty$ first at fixed $L_{z}$, when (\ref{e11}) should remain finite. Then finally, we take $L_{z} \rightarrow \infty$ to obtain the universal function $\mathcal{F}_{\mathcal{N} \mathrm{q}}$.

\subsection{Numerical results}
\label{sec:staticnum}

We use the Swendsen-Wang algorithm to simulate the classical 3D Ising model on a slab geometry with periodic boundary conditions, for system sizes up to $1024 \times 1024 \times 32$~\cite{swendsenNonuniversalCriticalDynamics1987a,troyerClassicalQuantumMonte}. All simulations are conducted at the classical critical coupling~\cite{Ferrenberg18}, corresponding to the quantum critical point $g = g_c$. Averages are reported over at least 100 bins, where each bin consists of $10^5$ Monte Carlo steps, and error estimates are obtained by bootstrapping~\cite{efronIntroductionBootstrap1994,wassermanAllStatisticsConcise2010}. After $10^5$ equilibration steps, we varied the bin size between $2\times10^4$ to $10^5$ steps and confirmed that the error estimates do not increase, indicating that the bin size well exceeds the autocorrelation time. 

In practice, we use a definition of the correlation length based on the static structure factor, $S(q)$~\cite{sandvik2010computational}, where $S(q) = \chi_{\mathrm{q}}(k, i\omega_n)$ for $q = (k, -\omega_n)$:
\begin{equation}
    \sigma_{q} = \frac{1}{\sqrt{N}}\sum_j \sigma_j e^{-iq r_j}\,, \quad S(q) = \langle \sigma_{-q} \sigma_{q}\rangle\,,
\end{equation}
where $\sigma_j$ is a spin at position $r_j$ and $L \times L \times L_z = N$. For $|q| = \frac{2\pi}{L}$, the shortest wave-vectors along the spatial axes, $q_x = (|q|, 0, 0)$ and $q_y = (0, |q|, 0)$, are used to estimate the correlation length up to $O(q^2)$: 
\begin{equation}
\xi^2_{\mathrm{q}} \simeq \frac{1}{q^2} \Big(\frac{2 S(0)}{S(q_x) + S(q_y)} - 1\Big)
\label{eq:corr1qnum}
\end{equation}

\begin{figure}[!hbtp]
\centering
\includegraphics[width=\textwidth]{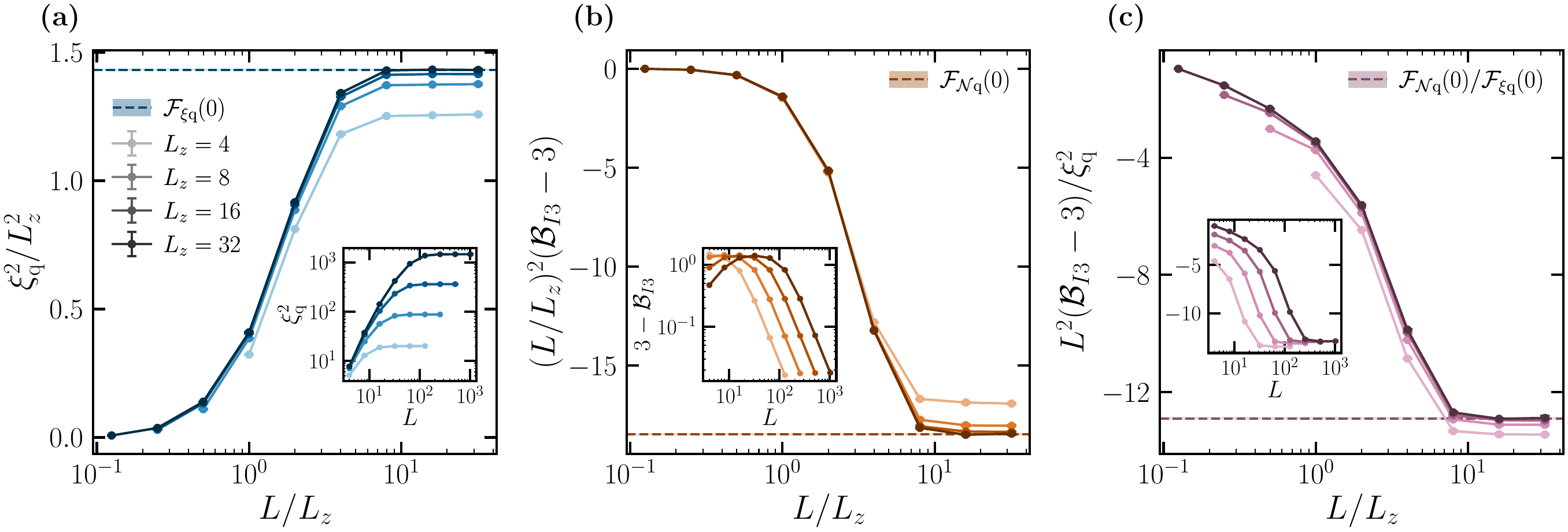}
\caption{Monte Carlo simulation results of the 3D Ising model at the classical critical coupling, up to system size $1024 \times 1024 \times 32$. Rescaling of (a) the correlation length given by (\ref{eq:30}) and (b) the deviation from Gaussian expectations given by (\ref{e11}), yielding estimates $\mathcal{F}_{\xi \mathrm{q}}(0) \approx 1.432(3)$ and $\mathcal{F}_{\mathcal{N} \mathrm{q}}(0) \approx -18.48(6)$.
Insets: Depict correlation length and deviation from Gaussian expectations before rescaling. (c) The ratio of (b) and (a) with estimate $\mathcal{F}_{\mathcal{N} \mathrm{q}}(0)/\mathcal{F}_{\xi \mathrm{q}}(0) \approx -12.90(5)$, where the inset depicts the ratio as a function of $L$.}
\label{fig2}
\end{figure}

In Fig.~\ref{fig2}(a,b), we observe that the rescaled observables are consistent with the scaling forms given in (\ref{eq:30}) and (\ref{e11}) as $L_z$ increases. Likewise, in Fig.~\ref{fig2}(c), we see that their ratio approaches a plateau as $L/L_z$ increases. Taking the average of the two largest simulations at $L_z = 32$, we estimate 
\begin{align}
\mathcal{F}_{\xi \mathrm{q}}(0) \approx 1.432(3)\,, \quad \mathcal{F}_{\mathcal{N} \mathrm{q}}(0) \approx -18.48(6)\,, \quad \mathrm{and} \quad \mathcal{F}_{\mathcal{N} \mathrm{q}}(0)/\mathcal{F}_{\xi \mathrm{q}}(0) \approx -12.90(5)\,, \label{numF}
\end{align}
which can be compared to the leading $\epsilon = 3-d$ results, $\mathcal{F}_{\xi \mathrm{q}}(0) \approx 0.455...$ and $\mathcal{F}_{\mathcal{N} \mathrm{q}}(0) \approx -10.94...$. 

The large deviation from the $\epsilon$ expansion is not unexpected, given the inability to define a systematic method at higher orders~\cite{SS97,SS99}. 

As a rough convergence check, the same averaging procedure for $L_z = 16$ results in a maximum relative difference of $1.2\%$ from the $L_z=32$ estimates in (\ref{numF}). We note two possible improvements in the estimation procedure. At fixed $L_z$, performing a finer sweep in $L$ could yield asymptotic estimates beyond a simple average of the largest simulations, such as an estimation of the $O(q^2)$ coefficient in $\xi_{\mathrm{q}}^2$, or the potentially exponential convergence rate of $\mathcal{F}_{\mathcal{N}\mathrm{q}}(0)$~\cite{caselleHighprecisionEstimateG42000}. Similarly, a finer sweep in $L_z$ could enable extrapolation to the $L_z \rightarrow \infty$ limit using correction terms~\cite{Ferrenberg18}. 

In related work, \cite{Barrat26} estimates the 3D Ising thermal screening mass, $m_{\mathrm{th}} \sim  \xi_{\mathrm{exp}}/L_z $, from the thermal bootstrap, where the correlation length $\xi_{\mathrm{exp}}$ measures the exponential decay of the spatial two-point function; in addition, \cite{Barrat26,Matos26new} both compute Monte Carlo estimates. 
Our result for $1/\sqrt{\mathcal{F}_{\xi \mathrm{q}}(0)}$ measures the second-moment correlation length, which is not precisely the same quantity, but is expected to be numerically close \cite{Bray76,Vicari99}. 
Our result $1/\sqrt{\mathcal{F}_{\xi \mathrm{q}}} \approx 0.8357(9)$ compares to estimates for $\xi_{\mathrm{exp}}$ of 
$0.834(8)$ \cite{Barrat26} and $0.8306(11)$ \cite{Matos26new} in Monte Carlo, and $0.82(4)$ and $0.79(8)$ in bootstrap \cite{Barrat26}.

\section{Classical $\Phi^{4}$ field theory}
\label{sec:I}

This section considers the classical $\Phi^4$ field theory in $2+0$ dimensions. In principle, our discussion here is independent of Section~\ref{sec:II} on the quantum Ising model. The connection between the two models will be made in Section~\ref{sec:III}.

The $\Phi^4 $ field theory is strongly coupled, but its classical nature enables accurate computer simulations, which allows precise determination of its universal static correlators.
In classical mechanics, equal and unequal time correlators can be considered separately and
equal time correlators are independent of the dynamics, and depend only upon the potential energy. The classical $\Phi^{4}$ field theory has potential energy
\begin{align}
\mathcal{V}[\Phi]=\int d^{2} x\left[\frac{1}{2}(\nabla \Phi)^{2}+\frac{\widetilde{R}}{2} \Phi^{2}+\frac{U}{24} \Phi^{4}\right] \,.
\end{align}
The partition function at a temperature $T$ is 

\begin{align}
\mathcal{Z}=\int \mathcal{D} \Phi \exp \left(-\frac{\mathcal{V}[\Phi]}{T}\right) \,,
\label{eq:2}
\end{align}
where the leading $1/T = L_z$ is obtained from the temporal integral of the quantum theory. A typical correlator of interest is the equal time structure factor,
\begin{align}
S_{\mathrm{c}}(k)=\frac{1}{\mathcal{Z}} \int \mathcal{D} \Phi \exp \left(-\frac{\mathcal{V}[\Phi]}{T}\right) \int d^{2} x e^{-i k x} \Phi(x) \Phi(0) \equiv \int d^{2} x e^{-i k x}\langle\Phi(x) \Phi(0)\rangle \,.
\end{align}

To perform the functional integral, we have to place the field theory on a lattice. Let us assume a square lattice of spacing $a$. A key assertion is that results are independent of the lattice as $a \rightarrow 0$, a single mass renormalization~\cite{Loinaz:1997az}. This renormalization is equivalent to replacing $\widetilde{R}$ by $R$, where
\begin{align}
\widetilde{R}=R-\frac{T U}{2} \int_{-\pi / a}^{\pi / a} \frac{d k_{x} d k_{y}}{4 \pi^{2}} \frac{1}{\left(2 / a^{2}\right)\left[2-\cos \left(k_{x} a\right)-\cos \left(k_{y} a\right)\right]+R} \,.
\label{eq:rtilde}
\end{align}
After all lattice results are expressed in terms of $R$, then the claim is that no further renormalizations are needed, and the limit $a \rightarrow 0$ exists, and is independent of the lattice choice. Notice that we assume that $R>0$, and that as $R$ ranges from 0 to $+\infty$, $\widetilde{R}$ ranges from $-\infty$ to $+\infty$.

Assuming the existence of this limit, we can use naive dimensional analysis to determine the scaling forms of equal-time correlators. The equal-time structure factor obeys
\begin{align}
S_{\mathrm{c}}(k)=\frac{T}{R} \mathcal{F}_{S \mathrm{c}}\left(\frac{k}{\sqrt{R}}, \frac{T U}{R}\right) \,,
\label{eq:5}
\end{align}
where the function $\mathcal{F}_{S \mathrm{c}}(\bar{k}, \mathcal{G})$ is universal ($\bar{k} \equiv k/\sqrt{R}$). 

Here, we have introduced the dimensionless {\it Ginzburg number\/}
\begin{align}
\mathcal{G} \equiv \frac{T U}{R} \,,
\end{align}
and all physical properties are functions only of $\mathcal{G}$. The parameter $R$ merely sets the unit of inverse-length-squared.

As $\mathcal{G}$ is increased from 0 to $\infty$, there is a phase transition in the universality class of the two-dimensional classical Ising model with Onsager exponents. This phase transition takes place at a critical value $\mathcal{G}=\mathcal{G}_{c}$, and the $\Phi \leftrightarrow-\Phi$ symmetry is spontaneously broken for $\mathcal{G}>\mathcal{G}_{c}$ (see Fig.~\ref{fig1}). The value of $\mathcal{G}_{c}$ has been estimated using a variety of lattice simulation techniques, such as Monte Carlo and tensor network methods~\cite{Loinaz:1997az,bronzinNewMonteCarlo2019,durrCriticalCoupling2026,vanheckeEntanglementScaling2022}:
\begin{align}
\mathcal{G}_{c} \simeq 66.6 \ldots
\label{eq:Gc}
\end{align}

As in Eq.~(\ref{defqxi}), we define the second-moment correlation length by 
\begin{align}
\xi_{\mathrm{c}}^{2}=\left.S_{\mathrm{c}}(k) \frac{\partial\left[S_{\mathrm{c}}(k)\right]^{-1}}{\partial k^{2}}\right|_{k^2=0} \,.
\end{align}
Then (\ref{eq:5}) implies the scaling form
\begin{align}
\xi_{\mathrm{c}}^{2}=\frac{1}{R} \mathcal{F}_{\xi \mathrm{c}}(\mathcal{G}) \,.
\label{eq:9}
\end{align}
Analogous to Eq.~(\ref{eq:4point}), 
we measure the non-Gaussianity of the fluctuations by computing the strength of the $\Phi^{4}$ coupling by the connected 4-point correlator:
\begin{align}
\begin{aligned}
S_{4 \mathrm{c}}\left(x_{1}, x_{2}, x_{3}, x_{4}\right)= & \left\langle\Phi\left(x_{1}\right) \Phi\left(x_{2}\right) \Phi\left(x_{3}\right) \Phi\left(x_{4}\right)\right\rangle-\left\langle\Phi\left(x_{1}\right) \Phi\left(x_{2}\right)\right\rangle\left\langle\Phi\left(x_{3}\right) \Phi\left(x_{4}\right)\right\rangle \\
& -\left\langle\Phi\left(x_{1}\right) \Phi\left(x_{3}\right)\right\rangle\left\langle\Phi\left(x_{2}\right) \Phi\left(x_{4}\right)\right\rangle-\left\langle\Phi\left(x_{1}\right) \Phi\left(x_{4}\right)\right\rangle\left\langle\Phi\left(x_{2}\right) \Phi\left(x_{3}\right)\right\rangle \,.
\end{aligned} \label{eq:11}
\end{align}
From this correlator, as in Eq.~(\ref{eq:defN}), we define a ratio, $\mathcal{N}_{\mathrm{c}}$, which is independent of the field scale of $\Phi$, and which will be useful in matching to the quantum model:
\begin{align}
\mathcal{N}_{\mathrm{c}}=\frac{1}{T\left[S_{\mathrm{c}}(k=0)\right]^{2}} \int d^{2} x_{1} d^{2} x_{2} d^{2} x_{3} S_{4 \mathrm{c}}\left(0, x_{1}, x_{2}, x_{3}\right) \,. \label{eq:12}
\end{align}
Similar to (\ref{eq:5}), we can deduce that $\mathcal{N}_{\mathrm{c}}$ obeys the scaling form
\begin{align}
\mathcal{N}_{\mathrm{c}}=\frac{1}{T R} \mathcal{F}_{\mathcal{N} \mathrm{c}}(\mathcal{G}) \,. \label{eq:13}
\end{align}

The ratio $\mathcal{N}_{\mathrm{c}}$ is related to the Binder ratio of the classical $\Phi^4$ field theory, $\mathcal{B}_{I 2}$, defined as in Eq.~(\ref{eq:defBq}):
\begin{align}
M_{I 2}=\int_{0}^{L} d^{2} x \, \Phi(x) \,, \quad \mathcal{B}_{I 2}=\frac{\left\langle M_{I 2}^{4}\right\rangle}{\left\langle M_{I 2}^{2}\right\rangle^{2}} \,.
\end{align}
Then
\begin{align}
\mathcal{N}_{\mathrm{c}}=\frac{L^{2}}{T}\left(\mathcal{B}_{I 2}-3\right) \,.\label{eq:15c}
\end{align}
Note that we take the $L \rightarrow \infty$ limit in (\ref{eq:12}) and (\ref{eq:15c}) at a fixed $\mathcal{G} < \mathcal{G}_{c}$, and the $L \rightarrow \infty$ limit of (\ref{eq:15c}) is finite in this limit. So there is no relation of $\mathcal{N}_{\mathrm{c}}$ to the universal value of $\mathcal{B}_{I 2}$ at $\mathcal{G}=\mathcal{G}_{c}$, and $\mathcal{N}_{\mathrm{c}}$ diverges as $\mathcal{G} \nearrow \mathcal{G}_{c}$.

Perturbative expansions for such correlators in powers of $\mathcal{G}$ have been discussed in Ref.~\cite{SS99}. But these are not useful, as we will be interested in larger values of $\mathcal{G}$ close to Eq.~(\ref{eq:Gc}).

\subsection{Numerical results}
\label{sec:Phi4num}

We use Metropolis-Hastings sampling with a Swendsen-Wang update in the embedded Ising model to simulate the $2d$ $\Phi^4$ theory with lattice potential energy $V_{\ell}$~\cite{browerEmbeddedDynamics41989,Loinaz:1997az}: 

\begin{equation}
V_{\ell} = \sum_{\langle ij \rangle} \frac{1}{2}(\Phi_i - \Phi_j)^2 + \sum_i \frac{\tilde{R}_{\ell}}{2} \Phi_i^2 + \frac{U_{\ell}}{24}\Phi_i^4 \,,
\end{equation}
where $\Phi_i$ is a discretized field value at lattice site $i$, $\tilde{R}_{\ell} \equiv \tilde{R}a^2$, and $U_{\ell} \equiv U a^2$. We simulate lattices with periodic boundary conditions up to system size $1024 \times 1024$. We average over at least 150 bins, where each bin consists of $10^5$ Monte Carlo steps. (As in the 3D Ising Monte Carlo simulations, varying the bin size between $2\times10^4$ to $10^5$ steps after $10^5$ equilibration steps does not affect the error estimates, indicating that the bin size is well above the autocorrelation time.) 

We set $T=1$ and $a = 1$ (so the lattice and continuum parameters are interchangeable), and study the model at fixed values of $\mathcal{G} \in \{30, 35, 40, 45, 50\}$. To take the continuum limit at a given value of $\mathcal{G}$, we first take $L \rightarrow \infty$ at fixed $(R, U)$, and then take $R$, $U \rightarrow 0$. We study values of $R$ in the range $[0.00125, 1.28]$ and use (\ref{eq:rtilde}) to obtain the corresponding $\tilde{R}$ values. The numerical definition we use for $\xi^2_{\mathrm{c}}$ is analogous to (\ref{eq:corr1qnum}), for $L^2 = N$ and making the replacement $\sigma_i \rightarrow \Phi_i$.

\begin{figure}[!hbtp]
\centering
\includegraphics[width=\textwidth]{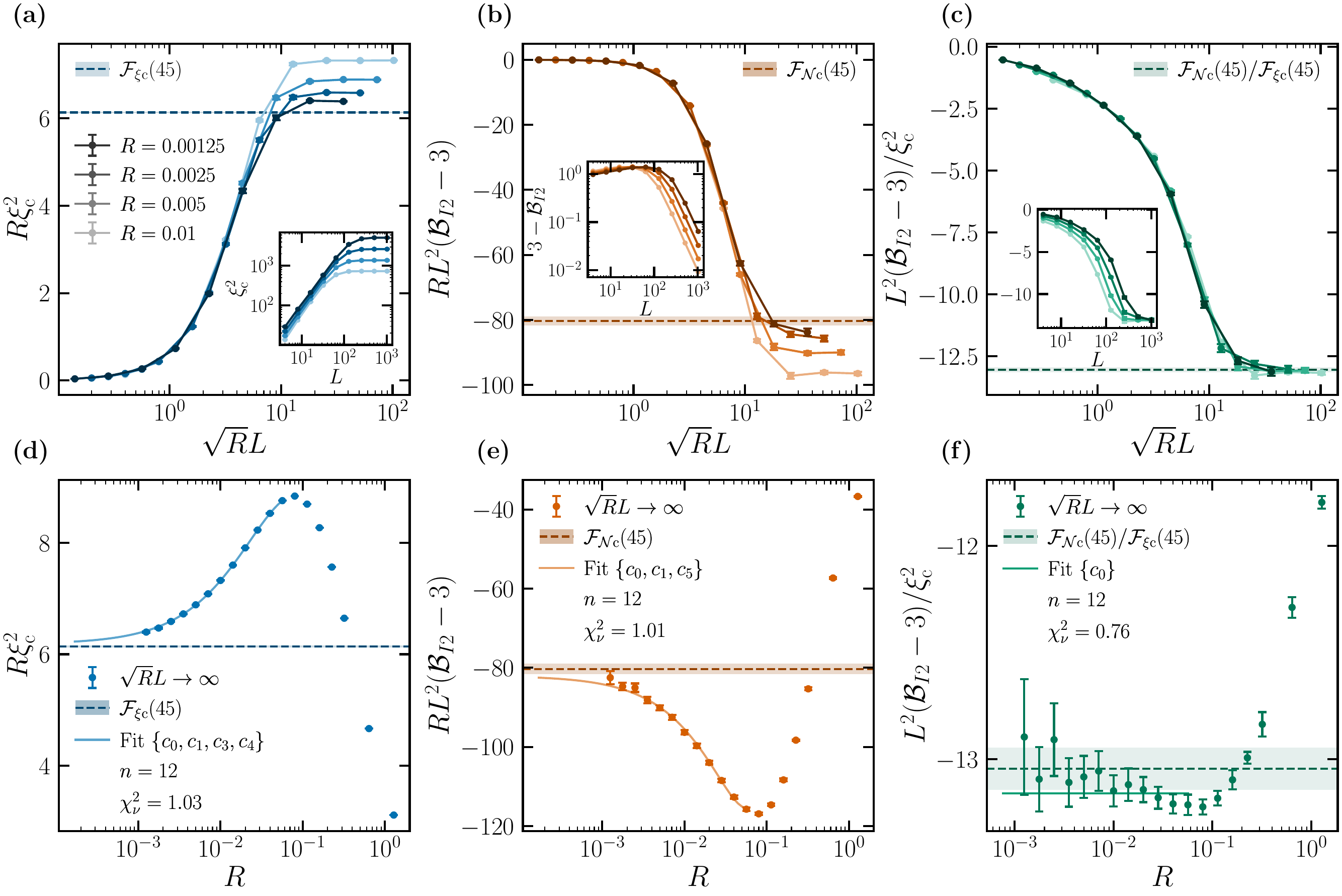}
\caption{Monte Carlo simulation of the $\Phi^4$ field theory on a square lattice in $d=2$ dimensions, up to system size $1024 \times 1024$ at $\mathcal{G} = 45$. Rescaling of (a) the correlation length given by (\ref{eq:9}) and (b) the deviation from Gaussian expectations given by (\ref{eq:13}). (c) The ratio of (b) and (a), where the inset depicts the ratio as a function of $L$. (d-f) Extrapolation to $R \rightarrow 0$ at the $\sqrt{R}L\rightarrow \infty$ plateau estimates of the three observables, where example fits using a subset of coefficients in (\ref{eq:Oextrap}) are depicted, alongside the number of fitting points $n$ and the $\chi^2_\nu$ value. The estimates of the limiting values are $\mathcal{F}_{\xi \mathrm{c}}(45) \approx 6.137(16)(9)$,  $\mathcal{F}_{\mathcal{N} \mathrm{c}}(45) \approx -80.3(11)(7)$, and $\mathcal{F}_{\mathcal{N} \mathrm{c}}(45)/{\mathcal{F}_{\xi \mathrm{c}}} (45)\approx-13.04(8)(6)$, where the systematic and statistical errors are reported separately. The $(\mathcal{G})$ superscript has been dropped from the $c_i^{(\mathcal{G})}$ for more compact notation. Additional values of $\mathcal{G}$ are shown in the Supplementary Material~\cite{SM}. 
}
\label{fig3}
\end{figure}

For $\mathcal{G} = 45$, we observe an approximate plateau in $R\xi_c^2$, $RL^2(\mathcal{B}_{I2} - 3)$, and $L^2(\mathcal{B}_{I2}-3)/\xi_c^2$ in the $R \rightarrow 0$,  $\sqrt{R}L \rightarrow \infty$ limit, seen in Fig.~\ref{fig3}(a-c). In particular, the $L=512$ and $L=1024$ data are consistent within statistical error. Using their average over this range as an estimate of the $\sqrt{R}L\rightarrow \infty$ plateau values, we observe a flow in the values of $R\xi_c^2$ and $RL^2(\mathcal{B}_{I2} -3)$ with $R$ in Fig.~\ref{fig3}(d,e). This nonlinear dependence on $R$ arises from the finite UV cutoff $\propto R$, and has previously been modeled in the numerical estimation of $\mathcal{G}_c$ using a linear combination of polynomial and logarithmic terms~\cite{schaichImprovedLatticeMeasurement2009,bronzinNewMonteCarlo2019,delcampComputingRenormalizationGroup2020,durrCriticalCoupling2026}. Interestingly, the ratio of the two observables in Fig.~\ref{fig3}(f) does not show as clear of a nonlinear dependence as the separate observables themselves, as shown by a constant fit to the six smallest $R$ values. These qualitative observations hold across the different values of $\mathcal{G}$ we studied-- see the Supplementary Material for additional results at different values of $\mathcal{G}$~\cite{SM}.  

We now describe the modeling procedure to estimate the $R$-independent quantities $\mathcal{O}(\mathcal{G})=\mathcal{F}_{\xi \mathrm{c}}(\mathcal{G})$, $\mathcal{F}_{\mathcal{N} \mathrm{c}}(\mathcal{G})$, and their ratio. For each observable $O(\mathcal{G}, R) = R\xi_c^2$, $RL^2(\mathcal{B}_{I2} - 3)$, and $L^2(\mathcal{B}_{I2} - 3)/\xi_c^2$, consider the ansatz introduced by~\cite{vanheckeEntanglementScaling2022},

\begin{equation}
 O(\mathcal{G}, R) \approx c_0^{(\mathcal{G})} + c_1^{(\mathcal{G})}R\log{R} + c_2^{(\mathcal{G})}R + c_3^{(\mathcal{G})}R^2\log(R)^2 + c_4^{(\mathcal{G})}R^2\log{R} + c_5^{(\mathcal{G})}R^2 + O(R^3)\,,
\label{eq:Oextrap}
\end{equation}
where the $c_i^{(\mathcal{G})}$ are fitting parameters, and $c_0^{(\mathcal{G})}$ is an estimate of $\hat{\mathcal{O}}(\mathcal{G})$. The $c_1^{(\mathcal{G})}$ and $c_2^{(\mathcal{G})}$ terms have been shown to arise from the two-loop ``setting sun" correction to the single mass renormalization of (\ref{eq:rtilde})~\cite{vanheckeEntanglementScaling2022}; a second-order expansion in those terms motivates the higher-order fitting parameters. 

Previous work has found that the estimates depend strongly on the particular ansatz; the systematic error between models tends to outweigh the statistical error of a given model. With this caveat in mind, we use a conservative error estimation approach in the extrapolation procedure, based on~\cite{durrCriticalCoupling2026}. The input $O(\mathcal{G}, R)$ is the average of the $L=512$ and $L=1024$ data where they agree within statistical error, which provides an estimate of the $\sqrt{R}L \rightarrow \infty$ values. We fit all combinations of parameters in addition to $c_0^{(\mathcal{G})}$ in (\ref{eq:Oextrap}) and vary the size of the fitting window. The fitting window corresponds to the 12--14 smallest $R$ values, a range that produces reasonable agreement between fit estimates~\cite{SM}. This produces an ensemble of $M$ models with estimates $\{\hat{\mathcal{O}}_i\}_{i=1}^M$ (dropping $\mathcal{G}$ for more compact notation).

Lastly, we compute the weighted average $\bar{ \mathcal{O}}$ and estimate the error from model uncertainty $\sigma^2_{\bar{ \mathcal{O}}}$ over the ensemble. The model weight is based on a variation of the Akaike information criterion (AIC), which penalizes a larger number of fitting parameters and possible over-fitting~\cite{borsanyiLeadingHadronicContribution2021,durrCriticalCoupling2026,jayBayesianModelAveraging2021a}. For the $i$-th model with AIC weight $w^{\mathrm{AIC}}_i$, $\chi^2$ statistic $\chi^2_i$, number of fitting parameters $k_i$, and fitting window of size $n_i$,

\begin{equation}
w^{\mathrm{AIC}}_i \propto \exp\Big(-\frac{1}{2}(\chi_i^2 +2k_i - n_i)\Big)\,, \quad \sum_{i=1}^M w^{\mathrm{AIC}}_i = 1\,.
\end{equation}
Then, 

\begin{align}
\bar{ \mathcal{O}} &= \sum_{i=1}^M w^{\mathrm{AIC}}_i \hat{\mathcal{O}}_i\,,\\
\sigma^2_{\bar{ \mathcal{O}}} &= \sum_{i=1}^Mw_i^{\mathrm{AIC}}(\hat{\mathcal{O}}_i - \bar{ \mathcal{O}})^2\,.
\end{align}
To estimate the statistical error, we carry out the AIC-weighted extrapolation procedure on $N_b = 400$ bootstrap samples of the Monte Carlo bins. The extrapolation estimates are summarized in Table~\ref{tab:2dphi4est} alongside their respective modeling and statistical errors. While the two contributions to the error are of similar magnitude, we find that the modeling uncertainty is consistently larger, in agreement with previous extrapolation studies for $\mathcal{G}_c$.

\begin{table}[!hbtp]
\setlength{\tabcolsep}{8pt} 
 \begin{tabular}{llll}
    \toprule
$\mathcal{G}$ & $\mathcal{F}_{\xi \mathrm{c}}(\mathcal{G})$ & $\mathcal{F}_{\mathcal{N} \mathrm{c}}(\mathcal{G})$ & $\mathcal{F}_{\mathcal{N} \mathrm{c}}(\mathcal{G})/{\mathcal{F}_{\xi \mathrm{c}}}(\mathcal{G})$\\
\midrule
30 & 2.313(3)(2) & -24.5(4)(3) & -10.56(9)(4) \\
35 & 3.008(6)(3) & -34.4(5)(3) & -11.38(12)(6) \\
40 & 4.129(9)(6) & -50.8(7)(5) & -12.30(10)(6) \\
45 & 6.137(16)(9) & -80.3(11)(7) & -13.04(8)(6) \\
50 & 10.18(5)(2) & -137(3)(2) & -13.6(2)(1) \\
 \end{tabular}
 \label{tab:2dphi4est}
 \caption{Estimates of universal scaling constants for different values of $\mathcal{G}$, followed by the respective modeling and statistical errors.}
 \end{table}

\section{Matching quantum Ising and classical $\Phi^4$ theory}
\label{sec:III}

This section compares the thermal quantum-critical properties of the Ising model in Section~\ref{sec:II} to those of the corresponding properties of a classical $\Phi^4$ field theory in 2+0 dimensions studied in Section~\ref{sec:I}. This connection was pointed out in Refs.~\cite{SS97,SS99}, and here we use the numerical results to obtain the couplings of the $\Phi^4$ field theory which match the properties of the Ising model in $2+1$ dimensions. The connection between the two models was discussed to leading order in an expansion in $\epsilon=3-d$ \cite{SS97,SS99}: the reasoning was that the typical excitation in quantum critical region has energy $\varepsilon \sim c / \xi$, and in the $\epsilon$ expansion we have from (\ref{e12})
\begin{equation}
\xi^{-2} \sim \epsilon \frac{T^{2}}{c^{2}}
\end{equation}
So the typical excitation has energy $\sim \sqrt{\epsilon} T$, and for small $\epsilon$ we can approximate the Bose function $1 /\left(e^{\varepsilon / T}-1\right)$ by the classical distribution $T / \varepsilon$. 

\subsection{Fluctuation-Dissipation ratio}
\label{sec:fdtr}

As noted in Eq.~(\ref{e32}), we can estimate the accuracy of the quantum-to-classical matching by examining the violation of the fluctuation-dissipation theorem by the classical approximation to the quantum response function. The fluctuation-dissipation theorem for the quantum Ising model is 
\begin{align}
S_\mathrm{q} (k, \omega) =  \frac{2}{1 - e^{-\omega/T}} \mbox{Im} \chi_\mathrm{q} (k, \omega) \approx \frac{2T}{\omega} \mbox{Im} \chi_\mathrm{q} (k, \omega)\,.
\label{STchi}
\end{align}
Integrating this classical approximation over $\omega$, and using the Kramers-Kronig relation to $\mbox{Re} \chi_\mathrm{q} (k, \omega)$, we deduce that the ratio in Eq.~(\ref{e32}) has the classical limit $\mathcal{C} =1$.
To leading order in the $\epsilon$ expansion for the quantum critical point in $2+1$ dimensions, we have
\begin{equation}
\mathcal{C} =\frac{\Theta}{2} \operatorname{coth}\left(\frac{\Theta}{2}\right) \quad, \quad \Theta^{2}=\frac{2 \pi^{2}}{9} \epsilon
\end{equation}
Setting $\epsilon=1$, we obtain $\mathcal{C} \approx 1.176 \ldots$. We now present numerical results for $\mathcal{C}$, and find that it is even closer to unity than this $\epsilon$ expansion estimate.

\begin{figure}[h]
\centering
\includegraphics[width=\textwidth]{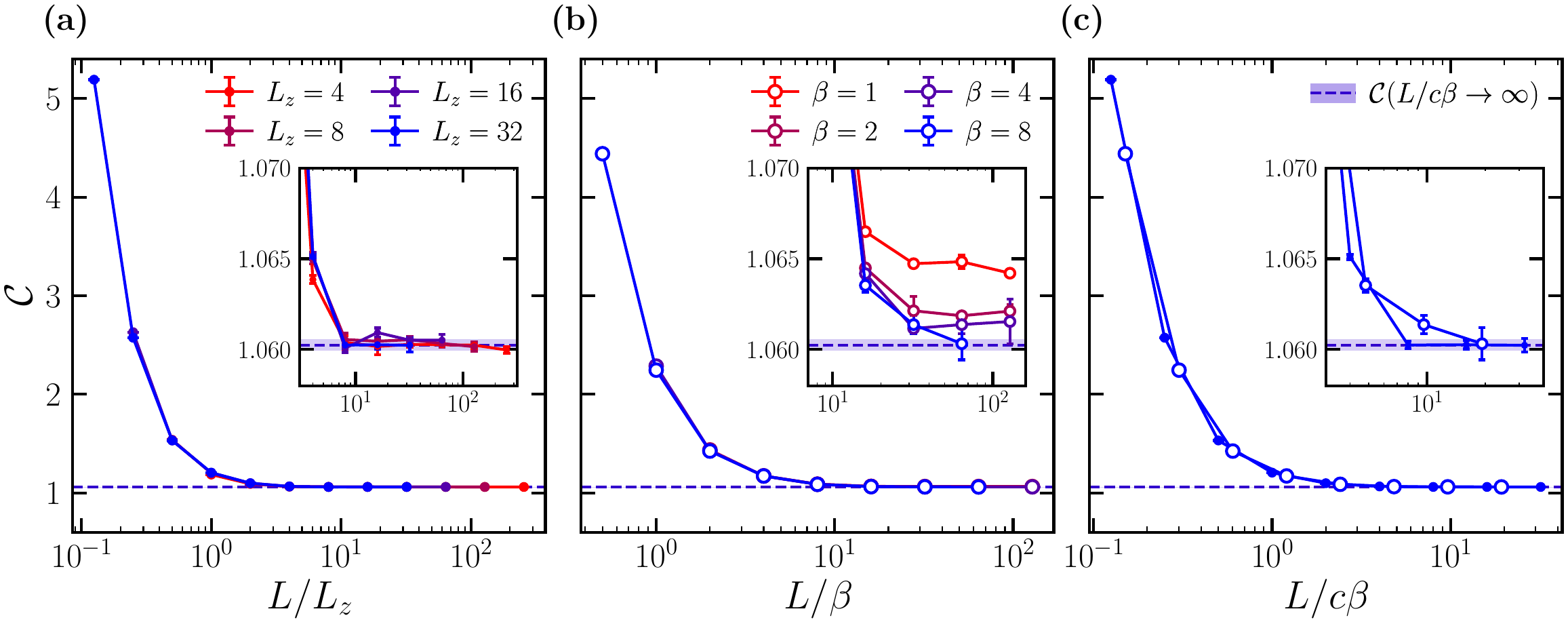}
\caption{(a) Numerical results for $\mathcal{C}$ obtained by Monte Carlo simulations of the 3D Ising model at critical coupling, up to system size $1024 \times 1024 \times 32$. (b) Numerical results for $\mathcal{C}$ obtained using the stochastic series expansion method for the quantum Ising model, up to system size $512 \times 512$. (c) Rescaling the $x$-axis by $c\beta$, where $c = 1,~ \beta \equiv L_z$ for 3D Ising and $c \approx 3.32(3)$ for the 2+1$d$ quantum Ising model~\cite{schulerUniversalSignaturesQuantum2016}. Only the largest $L_z$ and $\beta$ results are depicted for the two models, respectively. As $L/c\beta \rightarrow \infty$, $\mathcal{C} \approx 1.060(3)$ (purple dotted line). This numerical estimate can be compared to the estimate from the $\epsilon$ expansion, $\mathcal{C} \approx 1.176...$, and the fluctuation-dissipation theorem, $\mathcal{C} =1$.}
\label{fig4}
\end{figure}

Results from the 3D classical Ising model simulation of Section~\ref{sec:staticnum} for the ratio $\mathcal{C}$ in Eq.~(\ref{e32}) are shown in Fig. \ref{fig4}(a), where averaging over the two largest simulations at $L_z = 32$ yields an estimate of $\mathcal{C} \approx 1.060(3)$. This estimate agrees with the corresponding average for $L_z = 16$ up to statistical error.

We also computed $\mathcal{C}$ using direct simulation of the quantum Ising model in Eq.~(\ref{Hsquare}) at the critical coupling $\Gamma/J = 3.04438$ at several inverse temperatures $\beta=J/T$ using the approximation-free (i.e., effectively continuous-time) stochastic series expansion method \cite{Sandvik03}.
We obtained a consistent result, as shown in Fig.~\ref{fig4}(b). Moreover, rescaling the $x$-axis by the models' respective values of $c$ results in good agreement between the two sets of numerical simulations in Fig.~\ref{fig4}(c), demonstrating the universality of the $\beta \rightarrow \infty$, $L/c\beta \rightarrow \infty$ limits.

An interesting detail in the comparison between 
Figs.~\ref{fig4}(a) and (b) is that the quantum model has larger finite-size corrections; in the inset of (b), there is a clear overall increase in $\mathcal{C}$ away from the universal value with decreasing $\beta$ and $L$ at fixed $L/\beta$. In contrast, in Fig.~\ref{fig4}(a) these effects are almost invisible even for much smaller systems. A plausible reason for these different behaviors is the lack of microscopic space-time symmetry in the quantum case, where space is discrete but time is continuous, and the velocity is not unity. This breaking of the space-time symmetry implies the presence of an irrelevant perturbation that is lacking in the 3D classical model. Thus, for studying universal properties, the classical model is actually a better choice, although the quantum model still exhibits the same asymptotics.

\FloatBarrier

\subsection{Numerical matching}
\label{sec:nummatch}

The framework of the quantum-to-classical matching was illustrated in the phase diagram in Fig.~\ref{fig1}: we need to determine the classical parameters $R$ and $\mathcal{G}$ as a function of the quantum variables $g$ and $T$.
The central proposal of the present paper is that we perform the matching by comparing the results for the correlation lengths $\xi_{\mathrm{c}}^{2}$ and $\xi_{\mathrm{q}}^{2}$, and non-Gaussianities $\mathcal{N}_{\mathrm{c}}$ and $\mathcal{N}_{\mathrm{q}}$. 

Comparing the classical results in (\ref{eq:9}) and (\ref{eq:13}) for the scaling functions $\mathcal{F}_{\xi \mathrm{c}}$ and $\mathcal{F}_{\mathcal{N} \mathrm{c}}$, with the quantum results in (\ref{eq:30}) and (\ref{e10}) for the scaling functions $\mathcal{F}_{\xi\mathrm{q}}$ and $\mathcal{F}_{\mathcal{N} \mathrm{q}}$, we see that they are compatible if the dimensionless parameter $\mathcal{G}$ obeys the scaling form
\begin{align}
\mathcal{G}=\mathcal{F} \left(\frac{g-g_{c}}{T^{1 / \nu}}\right) \label{eq:43}
\end{align}

Our first task is to numerically determine the dimensionless scaling function $\mathcal{F}$. Equating the classical scaling forms in (\ref{eq:9}) and (\ref{eq:13}) to the quantum scaling forms in (\ref{eq:30}) and (\ref{e10}), we have 

\begin{align}
\frac{T \mathcal{N}_{\mathrm{c}}}{\xi_{\mathrm{c}}^{2}}= \frac{T \mathcal{B}_{\mathrm{q}}}{\xi_{\mathrm{q}}^{2}} \quad \Rightarrow \quad
\frac{\mathcal{F}_{\mathcal{N} \mathrm{c}}(\mathcal{G})}{\mathcal{F}_{\xi \mathrm{c}}(\mathcal{G})}= \frac{\mathcal{F}_{\mathcal{N} \mathrm{q}}\left(\displaystyle \frac{g-g_{c}}{T^{1 / \nu}}\right)}{\mathcal{F}_{\xi \mathrm{q}}\left(\displaystyle \frac{g-g_{c}}{T^{1 / \nu}}\right)} \label{eq:44}
\end{align}
A numerical estimate of this equation can yield the value of the classical Ginzburg number $\mathcal{G}$ in terms of the quantum coupling constant $g$, and hence the scaling function $\mathcal{F}$. Below, we will only determine the value $\mathcal{G}_\ast \equiv \mathcal{F}_{\mathcal{G}} (0)$ at $g=g_c$ (see Fig.~\ref{fig1}).

To complete the matching, we need to determine the value of $R$ in terms of the quantum coupling constant $g$. This we obtain by comparing (\ref{eq:9}) and (\ref{eq:30})
\begin{align}
R=\frac{T^{2}}{c^{2}} \frac{\mathcal{F}_{\xi \mathrm{c}}(\mathcal{G})}{\mathcal{F}_{\xi \mathrm{q}}\left(\displaystyle \frac{g-g_{c}}{T^{1 / \nu}}\right)} \label{eq:45}
\end{align}
It is interesting to compare the application of (\ref{eq:43}) and (\ref{eq:45}) to the classical scaling form for the structure factor in (\ref{eq:5}) with the quantum dynamic susceptibility in (\ref{e1}). It is easy to see that (\ref{e1}) and (\ref{eq:5}) are compatible only if $\eta=0$. As $\eta=0.036284(40)$ \cite{Hasenbusch21} is small, the classical approximation is quite accurate.

\begin{figure}
\centering
\includegraphics[width=0.4\textwidth]{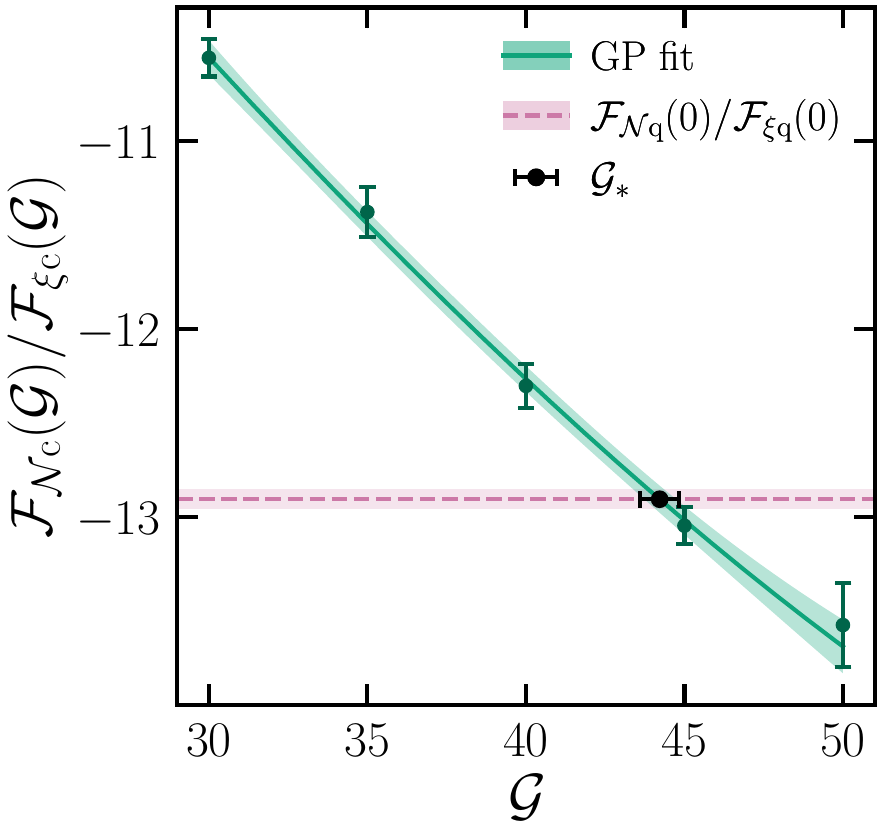}
\caption{Comparison of the classical and quantum ratios in (\ref{eq:44}), where $\mathcal{F}_{\mathcal{N} \mathrm{q}}(0)/\mathcal{F}_{\xi \mathrm{q}}(0) \approx -12.90(5)$ and $\mathcal{G}_{\ast} \approx 44.2(6)$. A Gaussian process is used to interpolate between the ratio estimates at different $\mathcal{G}$, where the $1\sigma$ uncertainty is shown~\cite{SM}.}
\label{fig5}
\end{figure}

We can now perform the matching in Eq.~(\ref{eq:44}), and the results are shown in Fig.~\ref{fig5}. We use Gaussian process (GP) regression with a squared-exponential kernel to interpolate between the estimates at different $\mathcal{G}$, with fitting details in the Supplementary Material~\cite{SM, rasmussenGaussianProcessesMachine2008,scikit-learn}. We find the value 
\begin{align}
\boxed{
\mbox{$\mathcal{G} = \mathcal{G}_\ast \approx 44.2(6)$ at $g=g_c$} 
} \label{Ggstar}
\end{align}
for the quantum-to-classical matching.
Inserting this value in Eq.~(\ref{eq:45}), along with the numerical values of $\mathcal{F}_{\xi \mathrm{c}}(\mathcal{G}_\ast)$ and $\mathcal{F}_{\xi \mathrm{q}} (0)$ we obtain one of our main results (reinserting fundamental constants)
\begin{align}
\boxed{
  c \sqrt{R} \approx 2.00(6) ~ \frac{k_B T}{\hbar} ~ \mbox{at $g=g_c$ and $\mathcal{G} =\mathcal{G}_\ast$}\,.}
  \label{Rplanckian}
\end{align}
This result will be important in the analysis of dynamics from the classical $\Phi^4$ theory in a subsequent paper. The classical equation of motion is \cite{SS99}
\begin{align}
\frac{1}{c^2} \frac{\partial^2 \Phi}{\partial t^2} =\nabla^{2} \Phi-\widetilde{R} \Phi-\frac{U}{6} \Phi^{3}\,,
\end{align}
and from this it is clear that $R^{-1/2}$ is the characteristic length, and $(c \sqrt{R})^{-1}$ is the characteristic time associated with the critical dynamics. The relation in Eq.~(\ref{Rplanckian})
therefore connects the classical rate $c\sqrt{R}$ to the universal quantum Planckian rate $\sim k_B T/\hbar$.

\section{Conclusions}

This paper has obtained new universal results on the strongly-coupled thermal quantum critical region of the quantum Ising model in two spatial dimensions.
These include the universal number $\mathcal{F}_{\xi {\mathrm q}} (0)$ characterizing the second-moment correlation length in  Eq.~(\ref{eq:30}),
and the universal number $\mathcal{F}_{\mathcal{N} {\mathrm q}} (0)$ characterizing the non-Gaussianity in Eq.~(\ref{e10}): their numerical values are in Eq.~(\ref{numF}). We also studied the fluctuation-dissipation ratio in Eq.~(\ref{e32}): our results are in Figs.~\ref{fig4},
showing a value only about $6\%$ larger than the classical fluctuation-dissipation ratio of unity.

This last agreement in the fluctuation-dissipation ratio supports the correspondence of the thermal quantum-critical Ising to the classical $\Phi^4 $ field theory proposed earlier \cite{SS97,SS99}. We also performed Monte Carlo simulations on this classical two-dimensional $\Phi^4$ field theory, and obtained in Table~\ref{tab:2dphi4est} the corresponding universal quantities for the correlation length, $\mathcal{F}_{\xi {\mathrm c}} (\mathcal{G})$, and the non-Gaussianity, $\mathcal{F}_{\mathcal{N} {\mathrm q}} (\mathcal{G})$. These universal quantities are now functions of a dimensionless `Ginzburg' number $\mathcal{G}$, which parameterizes the non-mean-field behavior of the classical $\Phi^4$ field theory, and is the analog of the coupling constant $g$ for the quantum Ising model.

Finally, we present a new matching procedure between the quantum Ising and classical $\Phi^4$ models in Section~\ref{sec:nummatch}: we matched the values characterizing the correlation length and non-Gaussianity. This matching determines the value of the classical Ginzburg number $\mathcal{G} = \mathcal{G}_\ast$ associated with the quantum critical coupling of the Ising model, $g=g_c$, as shown in Eq.~(\ref{Ggstar}). The matching also connected the length scale $1/\sqrt{R}$ characterizing the classical field theory to the physical temperature $T$ of the quantum Ising model, as shown in Eq.~(\ref{Rplanckian}).

The result in Eq.~(\ref{Rplanckian}) will be the key to relating the dynamics of the $\Phi^4$ field to the `Planckian' dynamics of the quantum Ising model.
A subsequent paper will present numerical results on dynamic spectral functions of the classical $\Phi^4$ field theory, and these are characterized by universal functions of $\omega/(c \sqrt{R})$. (where $c$ is the velocity of `light'). Eq.~(\ref{Rplanckian}) will then yield universal Planckian dynamic scaling functions of $\hbar \omega/(k_B T)$, without an arbitrary frequency scale factor.

We are co-ordinating submission of our work with related independent work \cite{Matos26new,Barrat26}.

\begin{acknowledgements}
We gratefully acknowledge J. Matos and J. Barrat for sharing unpublished work on the 3D Ising thermal screening mass.
J.W. and N.Y.Y. were supported by the U.S. Department of Energy, Office of Science, Award Number DE-SC0021013. J.W. also acknowledges support from the Department of Energy Computational Science Graduate Fellowship under award number DE-SC0022158.
A.W.S. was supported by the Simons Foundation under Grant No.~511064 and by a Fellowship from the John Simon Guggenheim Memorial Foundation.
N.Y.Y. also acknowledges support from a Simons Investigator award. 
S.S. was supported by NSF Grant DMR-2245246.
\end{acknowledgements}

\bibliography{refs}

\newpage



\section*{Supplementary material}

# Supplementary Information:
# Thermal quantum criticality of the Ising model in two spatial dimensions


Julia Wei,[1] Anders W. Sandvik,[2] Norman Y. Yao,[1] and Subir Sachdev[3]

[1] *Department of Physics, Harvard University, Cambridge MA 02138, USA*
[2] *Department of Physics, Boston University, 590 Commonwealth Avenue, Boston, Massachusetts 02215, USA*
[3] *Department of Physics and Leinweber Institute for Theoretical Physics, Harvard University, Cambridge MA 02138, USA*


## I. ADDITIONAL DATA FOR $\Phi^4$ SIMULATIONS AND FITTING

We show results at different values of $\mathcal{G}$, analogous to Fig. 3 in the main text, in Figs. S1 and S2. As $\mathcal{G}$ increases, converging to the scaling limit $R \to 0$, $\sqrt{R}L \to \infty$ increases in numerical difficulty. At our system sizes and values of $R$, this results in a larger extrapolation as $\mathcal{G}$ increases, seen in Fig. S3.

Next, we consider different fitting windows $[R_{\min}, R_{\max}]$ in Fig. S4. Error bars depict the total error, which is the combination of the statistical error from bootstrapping over Monte Carlo bins and the modeling error. We observe that the results are relatively stable to shifting $R_{\min}$, as the errors within one window are larger than shifts in the mean between fitting windows. We also identify a region of $R_{\max}$ values with similarly stable fits for all three measurements; in the main text, we set $R_{\min}$ to its smallest value and average across $R_{\max} \in \{0.0567, 0.08, 0.1131\}$, corresponding to the smallest 12 to 14 $R$ values in our dataset.

## II. FITTING PROCEDURE FOR $\mathcal{G}_*$ AND $\mathcal{F}_{\xi\mathrm{c}}(\mathcal{G}_*)$

In order to estimate $\mathcal{G}_*$, we use Gaussian process regression, a nonparametric method that models the mean $m(x)$ and covariance function $\mathrm{Cov}(f(x_i), f(x_j))$ of a process $f(x)$. In our case, $x = \mathcal{G}$, and $f(x)$ is either $\mathcal{F}_{\xi\mathrm{c}}(\mathcal{G})$ or $\mathcal{F}_{\mathcal{N}\mathrm{c}}(\mathcal{G})/\mathcal{F}_{\xi\mathrm{c}}(\mathcal{G})$. We use the squared-exponential kernel to model the covariance between function values, where $\sigma_f$ and $\ell$ are hyperparameters representing the signal variance and characteristic length scale, respectively [1]:

$$\mathrm{Cov}(f(x_i), f(x_j)) = K(x_i, x_j) = \sigma_f^2 \exp(-\frac{1}{2\ell^2}(x_i - x_j)^2)\,. \tag{1}$$

After specifying that the covariance between $N$ data points and uncertainties $\{x_i, y_i, \sigma_i\}_{i=1}^N$ is $\mathrm{Cov}(y_i, y_j) = K(x_i, x_j) + \sigma_i^2 \delta_{ij}$, the `scikit-learn` library is used to optimize the log marginal likelihood of the Gaussian process model over the two hyperparameters [2]. For $\mathcal{F}_{\mathcal{N}\mathrm{c}}(\mathcal{G})/\mathcal{F}_{\xi\mathrm{c}}(\mathcal{G})$, the optimized hyperparameters are $\sigma_f = 11.3$ and $\ell = 76.9$. The first-order estimate of the uncertainty on $\mathcal{G}_*$ is

$$\sigma^2(\mathcal{G}_*) = \frac{\sigma^2(\mathcal{F}_{\mathcal{N}\mathrm{q}}(0)/\mathcal{F}_{\xi\mathrm{q}}(0)) + K(\mathcal{G}_*, \mathcal{G}_*)}{m^{'2}(\mathcal{G}_*)}\,, \tag{2}$$

using the derivative $m'$ of the (smooth) Gaussian process mean. Uncertainties are written as $\sigma^2(\mathcal{G}_*) = \sigma^2_{\mathcal{G}_*}$ to make the subscripts larger.

After optimizing the same hyperparameters for $\mathcal{F}_{\xi\mathrm{c}}(\mathcal{G})$, we obtain $\sigma_f = 9.9$ and $\ell = 11.9$. For this Gaussian process, shown in Fig. S5, we observe that the first-order squared error term $m^{'2}(G_*)\sigma^2(\mathcal{G}^*) \simeq 0.1$ is much larger than the uncertainty of the Gaussian process $K(\mathcal{G}_*, \mathcal{G}_*) \simeq 0.0003$, so we may neglect covariances between the two

uncertainties and estimate $\mathcal{F}_{\xi_{\mathrm{c}}}(\mathcal{G}^*) \simeq 5.7(3)$. The slope error contribution is similarly much larger if we divide by $\mathcal{F}_{\mathrm{q}}(0)$ first, so we also neglect covariances between $\mathcal{F}_{\xi_{\mathrm{q}}}(0)$ and $\mathcal{G}_*$, resulting in the mean and first-order error estimate $\sqrt{\frac{\mathcal{F}_{\xi_{\mathrm{c}}}(\mathcal{G}_*)}{\mathcal{F}_{\xi_{\mathrm{q}}}(0)}} \simeq 2.00(6)$.

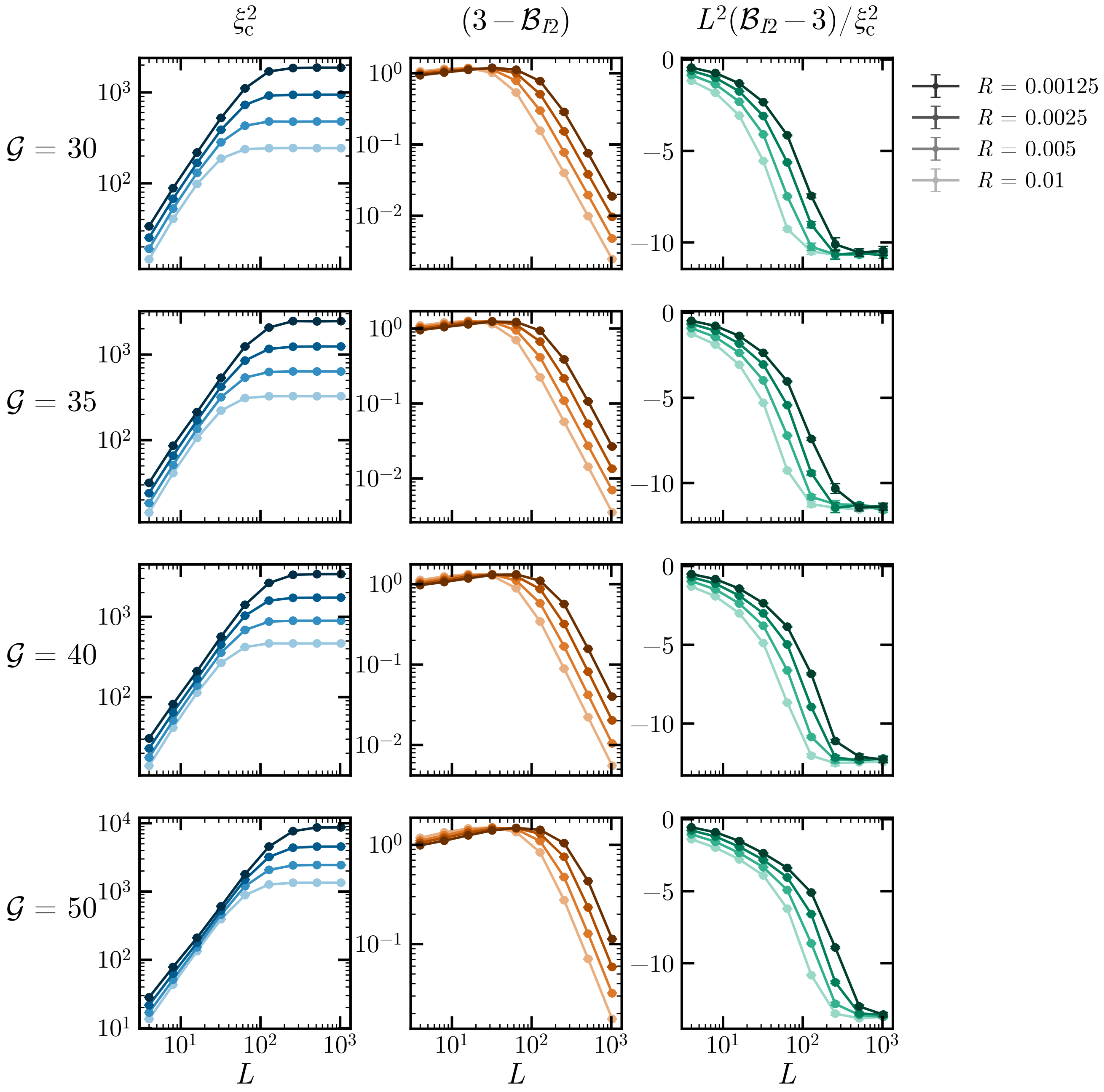



FIG. S1. Monte Carlo simulation of the $\Phi^4$ field theory on a square lattice, up to system size $1024 \times 1024$ at different values of $\mathcal{G}$. The measurements are depicted without rescaling, corresponding to the insets of Fig. 3 in the main text.

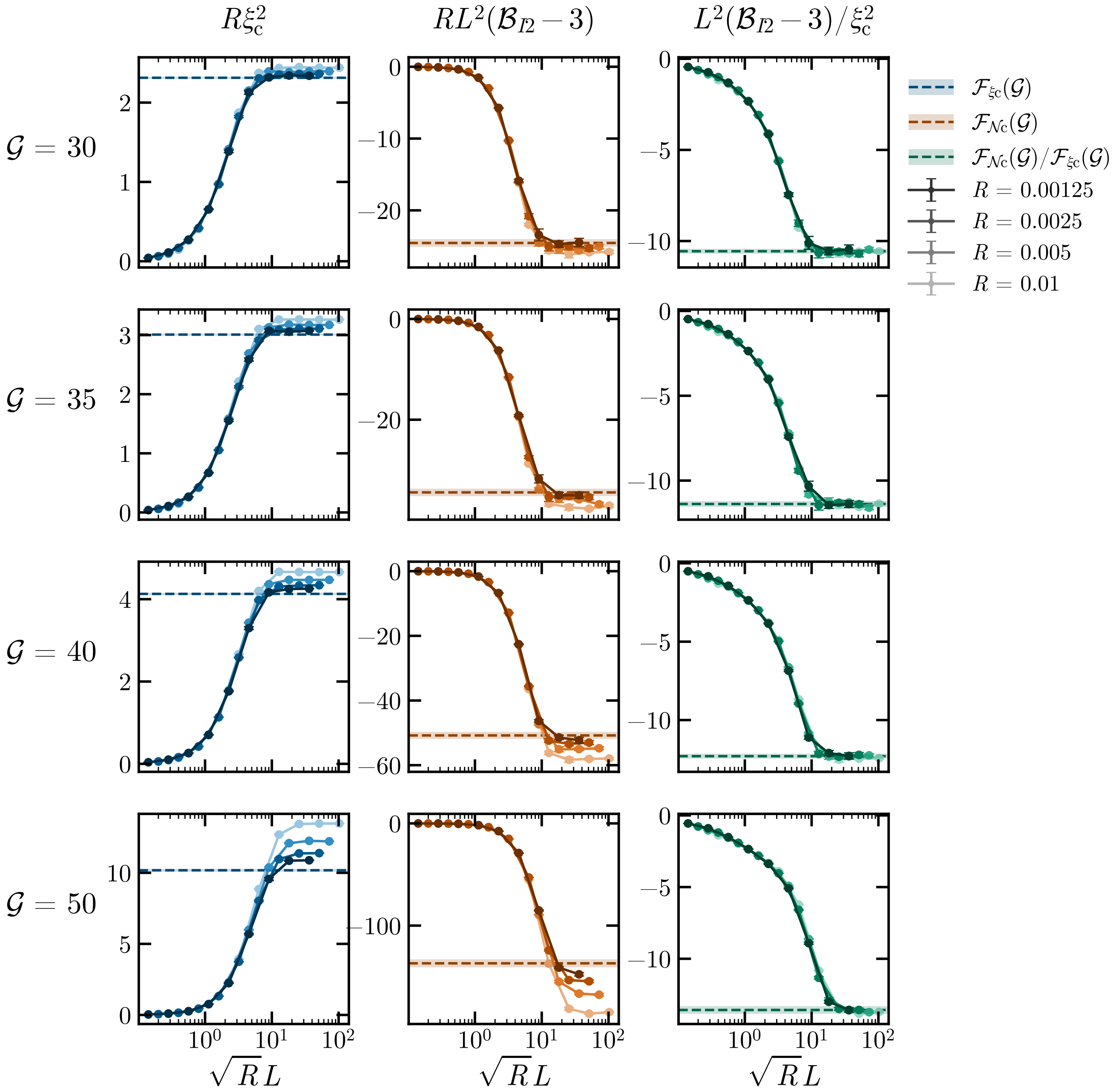


FIG. S2. Monte Carlo simulation of the $\Phi^4$ field theory on a square lattice, up to system size $1024 \times 1024$ at different values of $\mathcal{G}$. The rescaled measurements correspond to the top row of Fig. 3 in the main text.

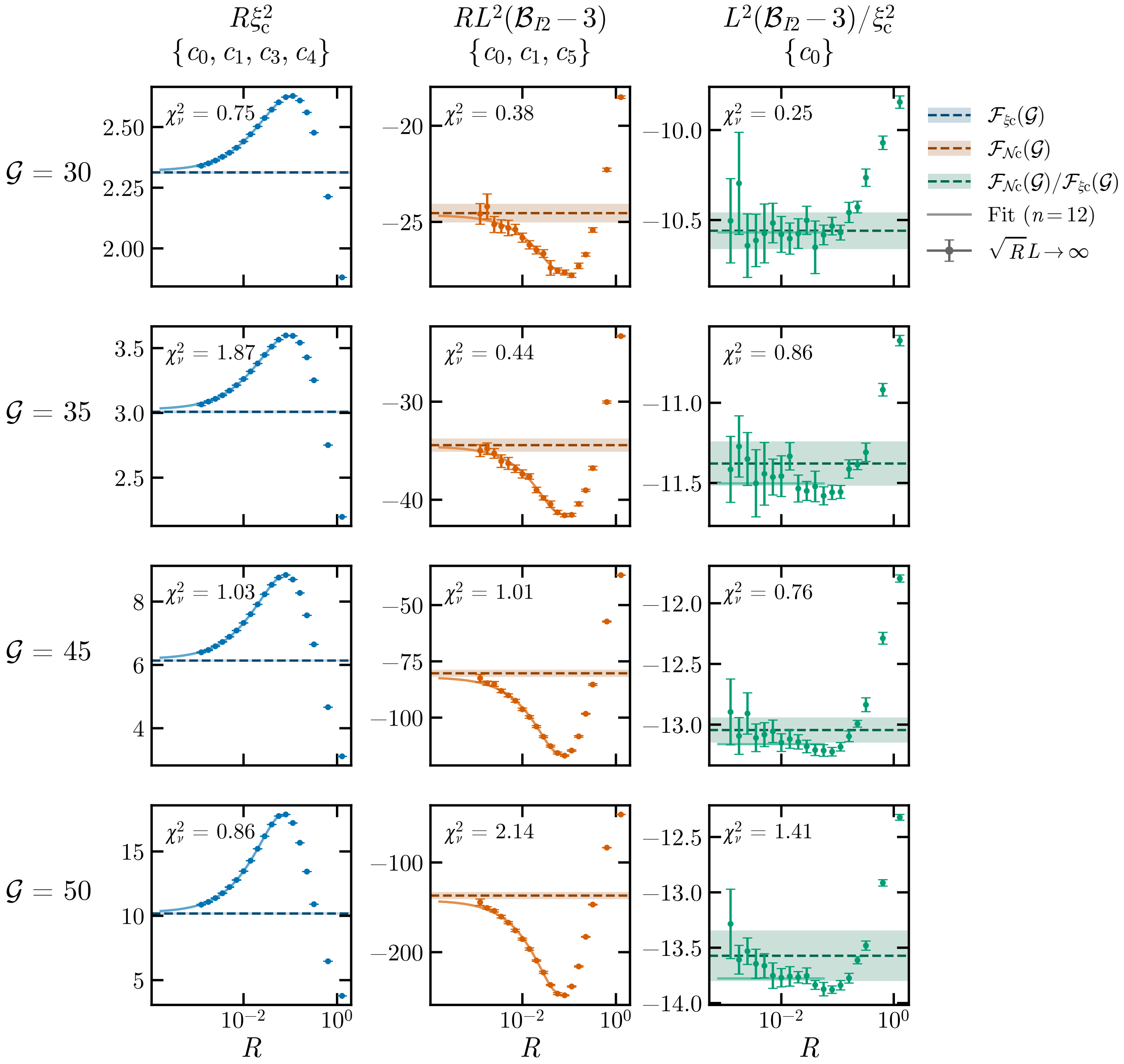



FIG. S3. Fits for different values of $\mathcal{G}$, corresponding to the bottom row of Fig. 3 in the main text. The fit coefficients for each measurement are shown at the top of the respective column, where the smallest $n = 12$ data points are used for each fit. The reduced chi-squared value ($\chi_\nu^2$) for each fit is shown.

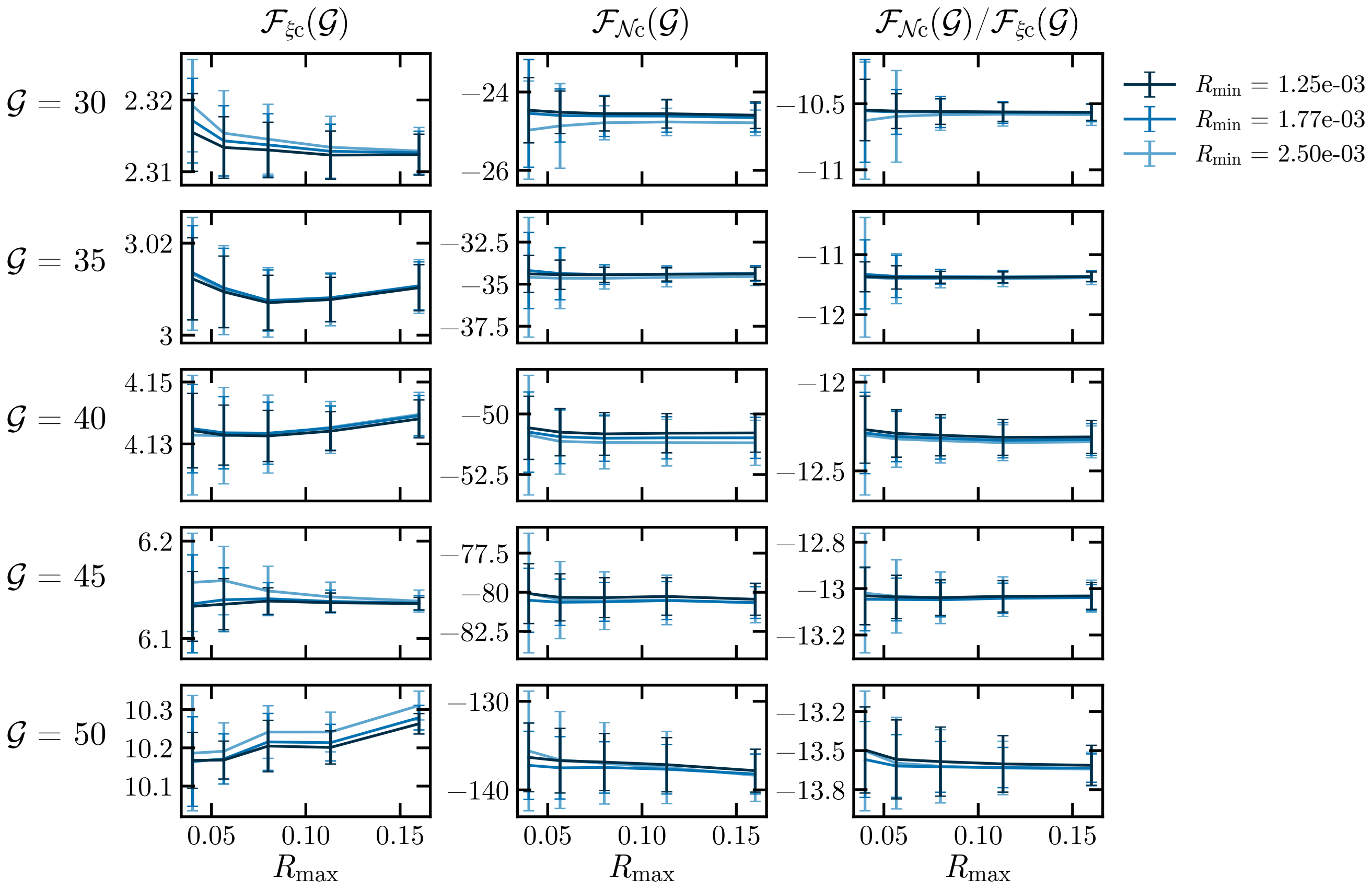


FIG. S4. We vary $[R_{\min}, R_{\max}]$ for different values of $\mathcal{G}$, finding reasonable agreement for a range of fitting windows. The total error is shown, which combines the statistical error from bootstrapping over the Monte Carlo bins with the modeling error.

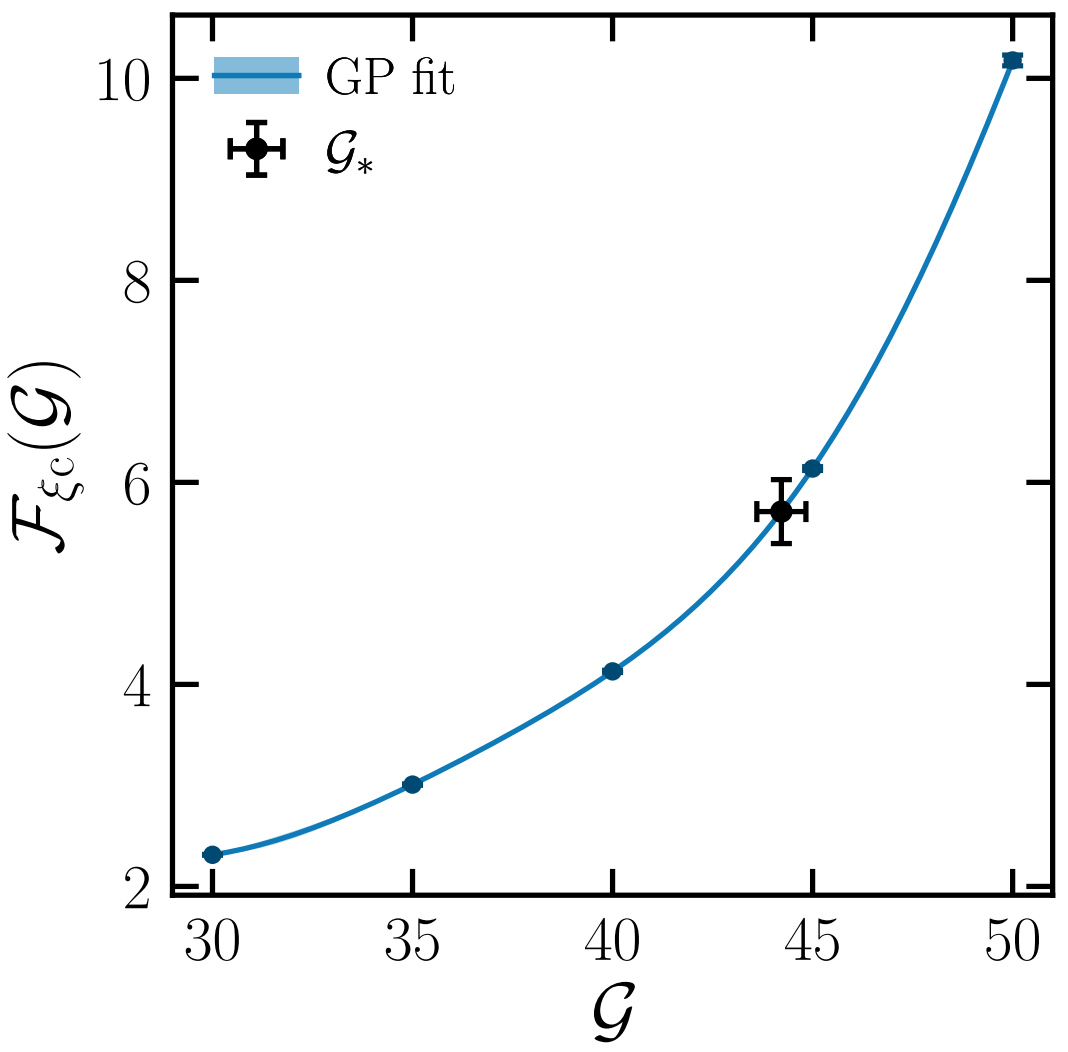


FIG. S5. Gaussian process model for $\mathcal{F}_{\xi_c}(\mathcal{G})$, where $G_*^* = 44.2(6)$ and $\mathcal{F}_{\xi_c}(\mathcal{G}_*) = 5.7(3)$. The $1\sigma$ uncertainty is shown for the Gaussian process.



\end{document}